\pdfoutput=1
\documentclass[journal,twocolumn]{IEEEtran}

\usepackage{amsmath,amssymb}
\usepackage{amsthm}
\usepackage{mathtools}
\usepackage{textcomp}
\usepackage{cite}

\usepackage{array}
\usepackage{multirow}

\usepackage{graphicx}

\usepackage[caption=false,font=footnotesize]{subfig}
\usepackage{rotating}
\usepackage{tabularx}
\usepackage{arydshln}
\usepackage{diagbox}
\usepackage[hidelinks]{hyperref}

\theoremstyle{plain}
\newtheorem{thm}{Theorem}[section]

\newtheorem{prop}[thm]{Proposition}

\theoremstyle{definition}

\theoremstyle{remark}

\newcommand{\expec}{\mathop{\mathbb{E}}}

\newcommand{\thickhat}[1]{\mathbf{\hat{\text{$#1$}}}}

\newcommand{\thicktilde}[1]{\mathbf{\tilde{\text{$#1$}}}}

\begin{document}
\title{POISE: Approximate Inference in Latent Structure Influence Models via Backward Message Products}

\author{Sajjad~Karimi,~\IEEEmembership{Member,~IEEE}   
\thanks{This work has been submitted to the IEEE for possible publication. Copyright may be transferred without notice, after which this version may no longer be accessible.}
\thanks{S. Karimi is with the School of Medicine, Emory University, Atlanta, U.S. (e-mail: sajjad.karimi@emory.edu).}
}

\maketitle

\begin{abstract}
Latent structure influence models (LSIMs) represent interacting hidden Markov chains through transition mixtures. We propose the product-form outgoing-influence smoothing estimator (POISE), a closed-form LSIM specialization of factored-frontier smoothing. Unlike additive LSIM backward recursions, POISE multiplies one conditional message per destination. For common incoming messages near neutrality, its normalized marginal agrees through second order with the reference marginal built from factorized inputs, with an explicit third-order mismatch; the squared-Euclidean-distance (SED) recursion generally differs at first order. POISE retains $\mathcal O(TC^2N^2)$ complexity and avoids SED's conditional-transition tensor and mixing coefficients. On random models with two to six channels, mean Hellinger distance to exact smoothing, averaged over all channels, is $0.0069$, against $0.0185$ for SED; on the channel with controlled outgoing strength, the POISE error is nearly unchanged, whereas that of SED rises to $0.0334$. Across 18 long-sequence conditions, the reduction relative to SED is $23$--$59\%$. Under persistent dense coupling, however, POISE exhibits rare extended overconfident errors and approximately $0.17$ percentage points lower state accuracy. In simulated classification, mean accuracy with POISE was within $0.2$ percentage points of exact expectation--maximization (EM) in all nine settings. In the tested implementations, the backward pass is $2.3$--$3.6$ times faster than SED at 32 channels. The results support improved average smoothing accuracy and computational efficiency, while identifying limits of the product closure.
\end{abstract}

\begin{IEEEkeywords}
Latent structure influence models, coupled hidden Markov models, approximate inference, smoothing, backward recursion, belief propagation, GPU computation.
\end{IEEEkeywords}

\IEEEpeerreviewmaketitle

\section{Introduction}
\label{sec:introduction}

\IEEEPARstart{M}{ultichannel} biomedical recordings contain interacting processes whose temporal dynamics and cross-channel dependencies carry information about physiological state. Coupled hidden Markov models (CHMMs) represent these processes by interacting latent chains, providing a probabilistic framework for state estimation, segmentation, classification, and connectivity analysis~\cite{brand1997coupled_2,murphy2002dynamic}. Their usefulness depends on inference that is accurate enough to preserve these interactions and fast enough to run at every iteration of expectation--maximization (EM) learning, on long recordings and on large collections of short sequences.

Latent structure influence models (LSIMs) address the parameter growth of general CHMMs by expressing each destination channel's transition distribution as a convex mixture of source-specific transition matrices~\cite{saul1999mixed,asavathiratham2001influence,dong2007modeling}. The coupling weights define a directed influence network, while the mixture structure gives a normalized transition model with polynomially many parameters. This compact parameterization does not eliminate posterior dependence between channels. For $C$ channels with at most $N$ states and a sequence of length $T$, dense forward--backward inference on the equivalent Cartesian-state model still costs $\mathcal O(TN^{2C})$. Practical LSIM analysis therefore relies on approximate inference.

Factorized belief representations, including the Boyen--Koller and factored-frontier approaches, provide established ways to limit inference cost in interacting dynamical systems~\cite{boyen1998tractable,murphy2001factored}. The factored-frontier algorithm is equivalent to one iteration of loopy belief propagation~\cite{pearl1988probabilistic,murphy1999loopy} on the dynamic Bayesian network with a forward--backward schedule~\cite{murphy2001factored}, and expectation propagation provides an iterative generalization~\cite{heskes2002expectation}. For a general transition model, however, the message from a node to one of its parents sums over all configurations of the remaining parents, which is exponential in their number; additive decompositions of conditional distributions are one established route to tractable belief-network inference~\cite{dagum1993additive}. Marginal forward--backward recursions with $\mathcal O(TC^2N^2)$ complexity have been derived for CHMMs with a product-form transition approximation~\cite{ghahjaverestan2016coupled}, and localized filtering and smoothing algorithms have been developed for high-dimensional factorial HMMs~\cite{rimella2022exploiting}. These deterministic approximations reduce cost by restricting the dependence retained during inference.

Sampling-based alternatives include MCMC for coupled hidden Markov and semi-Markov models~\cite{touloupou2020scalable,poyraz2023mixture}, simulation-based composite likelihoods~\cite{rimella2025simulation}, and twisted sequential Monte Carlo~\cite{migliorini2026efficient}. Here we target deterministic marginal inference with a closed-form backward pass.

Earlier work introduced tractable LSIM inference and parameter learning~\cite{karimi2020tractableinf,karimi2023tractablemle}, with applications to neural-mass connectivity, sleep staging, seizure detection, and ECG delineation~\cite{karimi2022transferentropy,karimi2023sleepfusion,karimi2026szfuse,karimi2026ecgdelineation}.

Two tractable LSIM smoothers are structured variational inference (SVI)~\cite{dong2007modeling} and the squared-Euclidean-distance (SED) recursion~\cite{karimi2020tractableinf,karimi2023tractablemle}. Both add destination messages, whereas the joint update built from factorized inputs multiplies destination factors. This difference motivates revisiting the backward recursion while retaining the existing forward pass; SED's additional conditional-transition and coefficient computations also leave scope for reducing practical cost.

We propose the product-form outgoing-influence smoothing estimator (POISE). Multiplying child messages is an established belief-propagation principle; our contribution is its closed-form LSIM specialization, a characterization of exact closure and third-order local mismatch, and a comparison with the first-order departure of SED. We evaluate both average accuracy and failure regimes against exact inference, and separately assess simulated classification after learning and computational cost.

MATLAB and Python implementations of POISE and the reference SED and SVI recursions, including batched GPU execution, are available in the open-source \texttt{chmm-lsim-x} repository at \url{https://github.com/sajjadkarimi91/chmm-lsim-x}; the Python package is distributed on PyPI as \texttt{chmm-lsim}.

\section{Background}\label{sec:background}

We review the LSIM structure and the marginal recursions underlying SED and SVI~\cite{dong2007modeling,karimi2020tractableinf,karimi2023tractablemle}.

\subsection{Model and Notation}

An LSIM contains $C$ channels, with hidden state $q_t^c\in\{1,\ldots,M(c)\}$ and observation $o_t^c\in\mathbb R^{L(c)}$ at $t=1,\ldots,T$. Let $\mathbf q_t=(q_t^1,\ldots,q_t^C)$ and $o_{1:T}$ denote all observations. Initial states are independent, with probabilities $\pi_m^c$, and emissions are conditionally independent across channels given their states. Destination $\xi$ selects a source $z_t^\xi=c$ with probability $\theta^{c,\xi}$. Its component transition matrix is defined by
\begin{equation}\label{eq:component_transition}
a_{m,n}^{c,\xi}=P(q_t^\xi=n\mid q_{t-1}^c=m,z_t^\xi=c),
\end{equation}
where $\sum_n a_{m,n}^{c,\xi}=1$, $\theta^{c,\xi}\geq0$, and $\sum_c\theta^{c,\xi}=1$. States at the next time step are conditionally independent given the current joint state. Thus,
\begin{equation}\label{eq:joint_lsim_transition}
P(\mathbf q_{t+1}=\mathbf n\mid\mathbf q_t=\mathbf m)=\prod_{c=1}^{C}\left[\sum_{w=1}^{C}\theta^{w,c}a_{m_w,n_c}^{w,c}\right].
\end{equation}
All transition indices are source-state first. The total outgoing strength is $\theta^\xi=\sum_c\theta^{\xi,c}$, with $0\leq\theta^\xi\leq C$ and $\sum_\xi\theta^\xi=C$.

The observation density is assumed to be a Gaussian mixture,
\begin{equation}\label{emission_probs}
b_m^c(o_t^c)=\sum_{k=1}^{D(c)}\omega_{m,k}^c\mathcal N(o_t^c;\mu_{m,k}^c,\Sigma_{m,k}^c),
\end{equation}
with nonnegative weights summing to one. We write $\lambda=\{\pi,A,\Theta,\omega,\mu,\Sigma\}$ for the model parameters.

\subsection{Forward and Smoothed Marginals}

The predicted, filtered, and smoothed marginals target
\begin{equation}\label{alpha_zee}
\alpha_{t|x}^\xi(m) = P(q_t^\xi=m\mid o_{1:x}),\qquad x\in\{t-1,t,T\}.
\end{equation}
Throughout the method, $\alpha_{t|t-1}^\xi$ and $\alpha_{t|t}^\xi$ are the quantities supplied by the existing factorized forward approximation. Its prediction and local observation update are
\begin{equation}\label{alpha_zee_3}
\alpha_{t|t-1}^\xi(m)=\sum_c\theta^{c,\xi}\sum_{n_c}a_{n_c,m}^{c,\xi}\alpha_{t-1|t-1}^c(n_c),
\end{equation}
\begin{equation}\label{b_tilde_3}
\begin{gathered}
\thicktilde b_m^\xi(o_t^\xi)=\frac{b_m^\xi(o_t^\xi)}{\sum_j\alpha_{t|t-1}^\xi(j)b_j^\xi(o_t^\xi)},\\
\alpha_{t|t}^\xi(m)=\alpha_{t|t-1}^\xi(m)\thicktilde b_m^\xi(o_t^\xi).
\end{gathered}
\end{equation}
The recursion starts from $\alpha_{1|0}^\xi=\pi^\xi$. Factoring the predictive distribution also gives the approximate sequence log-likelihood
\begin{equation}\label{obs_decom}
\log\widehat f(o_{1:T}\mid\lambda)=\sum_{t,c}\log\left[\sum_m\alpha_{t|t-1}^c(m)b_m^c(o_t^c)\right].
\end{equation}
The same forward procedure is retained by POISE.

Define the marginal backward parameter and its normalization by
\begin{equation}\label{beta_1}
\beta_t^\xi(m)=\frac{\alpha_{t|T}^\xi(m)}{\alpha_{t|t-1}^\xi(m)},\qquad\sum_m\alpha_{t|t-1}^\xi(m)\beta_t^\xi(m)=1,
\end{equation}
on states with positive predicted probability. Accuracy is measured on the exact and approximated smoothed marginals $\alpha_{t|T}^\xi(m)$. For distributions $P,Q$, we use
\begin{equation}\label{eq:hellinger_definition}
\begin{gathered}
H^2(P,Q)=\tfrac12\sum_m(\sqrt{P(m)}-\sqrt{Q(m)})^2,\\
H(P,Q)=\sqrt{H^2(P,Q)}.
\end{gathered}
\end{equation}
Both lie in $[0,1]$; $H$ is the metric used to report inference error.

\subsection{Existing Backward Recursions}

Under a factorized filtered belief, the conditional-transition approximation used by SED is
\begin{equation}\label{rho_1}
\begin{aligned}
\rho_{t+1}^{\xi,c}(m,n_c)&=\theta^{\xi,c}a_{m,n_c}^{\xi,c}\\
&\quad+\sum_{w\ne\xi}\theta^{w,c}\sum_j\alpha_{t|t}^w(j)a_{j,n_c}^{w,c}.
\end{aligned}
\end{equation}
SED combines these conditionals using coefficients $\thickhat d_t^{\xi,c}$ obtained from a squared Euclidean distribution-distance criterion~\cite{karimi2020tractableinf,karimi2023tractablemle}:
\begin{equation}\label{beta_5}
\beta_{t,\mathrm{SED}}^\xi(m)\propto\thicktilde b_m^\xi(o_t^\xi)\sum_c\thickhat d_t^{\xi,c}\sum_{n_c}\rho_{t+1}^{\xi,c}(m,n_c)\beta_{t+1}^c(n_c).
\end{equation}
Throughout the experiments, SVI denotes structured variational inference as implemented in the original MATLAB code supplied by the authors of~\cite{dong2007modeling}.

\section{Proposed Backward Recursion}\label{sec:method}

Earlier LSIM evaluations reported substantially larger smoothing than filtering errors~\cite{karimi2020tractableinf}. We first state the joint update implied by factorized inputs, then obtain a closed-form recursion from one further closure, and finally quantify the error of that closure. The resulting update multiplies child-to-parent messages as in factored-frontier smoothing~\cite{murphy2001factored}; what is specific to LSIMs is its closed form and the error analysis (Section~\ref{sec:bp_relation}). All comparisons in the derivation use common forward quantities and normalized incoming messages, $\sum_n\alpha_{t+1|t}^c(n)\beta_{t+1}^c(n)=1$.

\subsection{Factored Reference for One Backward Step}

For every source $w$ and destination $c$, define the component response and its filtered mean,
\begin{equation}\label{eq:component_message}
\begin{gathered}
r_t^{w,c}(m)=\sum_{n_c}a_{m,n_c}^{w,c}\beta_{t+1}^c(n_c),\\
\overline r_t^{w,c}=\sum_m\alpha_{t|t}^w(m)r_t^{w,c}(m).
\end{gathered}
\end{equation}
By (\ref{alpha_zee_3}), normalized incoming messages give
\begin{equation}\label{eq:mean_response_identity}
\sum_w\theta^{w,c}\overline r_t^{w,c}=\sum_n\alpha_{t+1|t}^c(n)\beta_{t+1}^c(n)=1.
\end{equation}

Let $\mathcal L_{t+1}(\mathbf n)=f(o_{t+1:T}\mid\mathbf q_{t+1}=\mathbf n)$ denote the exact joint future-evidence function. The exact backward contribution is
\begin{equation}\label{eq:exact_joint_backward}
B_t(\mathbf m)=\sum_{\mathbf n}P(\mathbf q_{t+1}=\mathbf n\mid\mathbf q_t=\mathbf m)\mathcal L_{t+1}(\mathbf n).
\end{equation}

We use two explicit factored representations:
\begin{equation}\label{eq:factorized_current_filter}
Q_t(\mathbf m)=\prod_w\alpha_{t|t}^w(m_w),
\end{equation}
\begin{equation}\label{eq:factorized_future_evidence}
\widehat{\mathcal L}_{t+1}(\mathbf n)=\prod_c\beta_{t+1}^c(n_c),
\end{equation}
where the latter replaces the joint evidence function up to a state-independent scale. This evidence closure is an additional approximation, not a consequence of defining marginal backward ratios. It is reimposed at each step because joint propagation introduces dependencies. Under mixing conditions, projected filtering has bounded error over time~\cite{boyen1998tractable,murphy2001factored}, but such bounds are not derived for the closures used here.

For these supplied inputs, the next-state sums separate exactly:
\begin{equation}\label{eq:joint_backward_propagation}
\widehat B_t(\mathbf m)=\prod_c\left[\sum_w\theta^{w,c}r_t^{w,c}(m_w)\right].
\end{equation}
Holding $m_\xi=m$ fixed gives the marginal contribution and reference smoother
\begin{equation}\label{eq:joint_marginal_target}
G_t^{\xi,\star}(m)=\sum_{\mathbf m^{\setminus\xi}}\left[\prod_{w\ne\xi}\alpha_{t|t}^w(m_w)\right]\widehat B_t(\mathbf m),
\end{equation}
\begin{equation}\label{eq:joint_target_smoother}
\alpha_{t|T,\star}^\xi(m)=\frac{\alpha_{t|t}^\xi(m)G_t^{\xi,\star}(m)}{\sum_j\alpha_{t|t}^\xi(j)G_t^{\xi,\star}(j)}.
\end{equation}

This is the exact marginal of the specified joint surrogate, not the exact LSIM smoother. Unlike the next-state sums, (\ref{eq:joint_marginal_target}) generally does not separate: destination factors share the remaining source variables. Direct summation has $\prod_{w\ne\xi}M(w)$ terms per retained state, although special coupling structures can reduce the cost, so the reference is used for analysis and for evaluation on small models rather than computed during inference.

The exact smoother remains the ultimate evaluation target. For fixed inputs, the Hellinger triangle inequality separates the reference discrepancy from the closure discrepancy:
\begin{equation}\label{eq:reference_error_bound}
\begin{aligned}
H(\alpha_{t|T,\mathrm{exact}}^\xi,\alpha_{t|T}^\xi)
&\leq H(\alpha_{t|T,\mathrm{exact}}^\xi,\alpha_{t|T,\star}^\xi)\\
&\quad+H(\alpha_{t|T,\star}^\xi,\alpha_{t|T}^\xi).
\end{aligned}
\end{equation}

The construction below addresses the second term for one step with common inputs; Section~\ref{sec:results} reports both distances for the complete recursions.

\subsection{Product Closure and Closed-Form Recursion}

Let the states of the remaining sources be independent draws $q_t^w\sim\alpha_{t|t}^w$, $w\ne\xi$, and collect their contribution to destination $c$ in
\begin{equation}\label{eq:other_source_contribution}
Y_t^{\xi,c}=\sum_{w\ne\xi}\theta^{w,c}r_t^{w,c}(q_t^w).
\end{equation}
The reference (\ref{eq:joint_marginal_target}) is then the expectation of a product of destination factors,
\begin{equation}\label{eq:reference_expectation}
G_t^{\xi,\star}(m)=\expec\left[\prod_c\left(\theta^{\xi,c}r_t^{\xi,c}(m)+Y_t^{\xi,c}\right)\right].
\end{equation}
The factors are dependent only through sources other than $\xi$ that feed more than one destination. POISE replaces the expectation of the product by the product of the expectations. Each factor then becomes
\begin{equation}\label{eq:destination_message}
\begin{aligned}
g_t^{\xi,c}(m)&=\theta^{\xi,c}r_t^{\xi,c}(m)+\sum_{w\ne\xi}\theta^{w,c}\overline r_t^{w,c}\\
&=\sum_{n_c}\rho_{t+1}^{\xi,c}(m,n_c)\beta_{t+1}^c(n_c),
\end{aligned}
\end{equation}
which is the conditional message of destination $c$ under (\ref{rho_1}). By (\ref{eq:mean_response_identity}), normalized incoming messages give the equivalent form
\begin{equation}\label{eq:destination_message_normalized}
g_t^{\xi,c}(m)=1+\theta^{\xi,c}\left[r_t^{\xi,c}(m)-\overline r_t^{\xi,c}\right],
\end{equation}
which involves only the response of the pair $(\xi,c)$. The closed-form contribution is $G_t^\xi(m)=\prod_cg_t^{\xi,c}(m)$. SED forms the same conditional messages but mixes them with the coefficients $\thickhat d_t^{\xi,c}$ in (\ref{beta_5}), whereas the factored reference multiplies one factor per destination. Substituting $G_t^\xi$ for the reference contribution yields the explicit POISE recursion:
\begin{equation}\label{beta_asvi_final}
\boxed{\beta_t^\xi(m)=\frac{\thicktilde b_m^\xi(o_t^\xi)}{Z_t^\xi}\prod_{c=1}^{C}\left\{1+\theta^{\xi,c}\left[r_t^{\xi,c}(m)-\overline r_t^{\xi,c}\right]\right\},}
\end{equation}
with
\begin{equation}\label{eq:backward_normalizer}
Z_t^\xi=\sum_j\alpha_{t|t}^\xi(j)\prod_{c=1}^{C}\left\{1+\theta^{\xi,c}\left[r_t^{\xi,c}(j)-\overline r_t^{\xi,c}\right]\right\}.
\end{equation}
The smoothed marginal is
\begin{equation}\label{eq:proposed_smoothed_marginal}
\alpha_{t|T}^\xi(m)=\alpha_{t|t-1}^\xi(m)\beta_t^\xi(m).
\end{equation}

Initialize $\beta_T^\xi=\thicktilde b_T^\xi$ and recurse backward, normalizing at every step so that (\ref{eq:mean_response_identity}) holds for the next step. The recursion has no free parameters. Destinations with $\theta^{\xi,c}=0$ contribute unit factors, so a channel with zero outgoing strength receives $\beta_t^\xi=\thicktilde b_t^\xi$ without a separate rule, and the update is continuous as $\theta^\xi\to0$. Each factor equals $\theta^{\xi,c}r_t^{\xi,c}(m)+\sum_{w\ne\xi}\theta^{w,c}\overline r_t^{w,c}$ and is therefore nonnegative; it can vanish for a state only when the other sources of destination $c$ contribute no mass, as for $\theta^{\xi,c}=1$ with $r_t^{\xi,c}(m)=0$. For $C=1$ the recursion reduces to the standard normalized HMM smoother. A zero-strength channel can still receive future information in the exact model through within-slice correlations omitted by the factorized belief.

In practice, the product is evaluated in the log domain, and each factor can be computed from its nonnegative source-sum form to avoid cancellation near zero.

\paragraph{Use within EM}
The learning experiments substitute POISE for the backward recursion in the earlier LSIM learning framework~\cite{karimi2023tractablemle}. The two-slice and source-assignment statistics required by EM are computed as in~\cite{karimi2023tractablemle}, with the POISE backward messages in place of SED's. Because single-channel smoothed marginals alone do not determine these statistics, the present closure analysis does not establish their accuracy or an EM ascent guarantee.

\subsection{Exactness and Local Agreement with the Reference}

The closure is exact when the destination factors in (\ref{eq:reference_expectation}) are independent.

\begin{prop}[Exact closure]\label{prop:exact_cases}
Let $\mathcal D_\xi=\{c:\theta^{\xi,c}>0\}$. If no source $w\ne\xi$ has positive coupling weight on a destination in $\mathcal D_\xi$ and on any other destination, then the POISE marginal (\ref{eq:proposed_smoothed_marginal}) equals the reference (\ref{eq:joint_target_smoother}). In particular, this holds when $\xi$ is the only source of each of its destinations, for any number of destinations.
\end{prop}
\begin{proof}
$Y_t^{\xi,c}$ depends only on the states of sources $w\ne\xi$ with $\theta^{w,c}>0$, which are independent across sources. Under the stated condition, the variables $Y_t^{\xi,c}$, $c\in\mathcal D_\xi$, are mutually independent and independent of those with $c\notin\mathcal D_\xi$, whose factors do not involve $m$. The expectation in (\ref{eq:reference_expectation}) therefore factorizes into $G_t^\xi(m)$ times a state-independent constant, which cancels in (\ref{eq:joint_target_smoother}).
\end{proof}

For general couplings, consider bounded perturbations of neutral incoming messages,
\begin{equation}\label{eq:backward_perturbation}
\beta_{t+1}^c(n)=1+\varepsilon u^c(n),\qquad\sum_n\alpha_{t+1|t}^c(n)u^c(n)=0,
\end{equation}
with $|\varepsilon|$ small enough to preserve positivity. These perturbations are analytical devices, not algorithmic parameters. For every source $w$, define
\begin{equation}\label{eq:transition_perturbation}
\begin{gathered}
v_t^{w,c}(m)=\sum_n a_{m,n}^{w,c}u^c(n),\\
\overline v_t^{w,c}=\sum_m\alpha_{t|t}^w(m)v_t^{w,c}(m),
\end{gathered}
\end{equation}
so that $r_t^{w,c}=1+\varepsilon v_t^{w,c}$. Let
\begin{equation}\label{eq:centered_response_and_covariance}
\begin{gathered}
\delta_t^{\xi,c}(m)=\theta^{\xi,c}\left[v_t^{\xi,c}(m)-\overline v_t^{\xi,c}\right],\\
K_t^{\xi,cc'}=\sum_{w\ne\xi}\theta^{w,c}\theta^{w,c'}\,\mathrm{Cov}_{\alpha_{t|t}^w}\!\left(v_t^{w,c},v_t^{w,c'}\right),
\end{gathered}
\end{equation}
denote the centered response of $\xi$ through destination $c$ and the covariance that the other sources induce between destinations $c$ and $c'$. For a distribution $\alpha$ over the states of a source and functions $f$ and $g$ of its state,
\begin{equation}\label{eq:state_covariance}
\begin{gathered}
\mathrm{Cov}_{\alpha}(f,g)=\sum_m\alpha(m)\,[f(m)-\overline f\,][g(m)-\overline g\,],\\
\overline f=\sum_m\alpha(m)f(m),
\end{gathered}
\end{equation}
which, with $\alpha=\alpha_{t|t}^w$, uses the same means as (\ref{eq:transition_perturbation}). Hence $K_t^{\xi,cc'}$ can be nonzero only if some source $w\neq\xi$ feeds both destinations, that is, $\theta^{w,c}\theta^{w,c'}>0$.

\begin{prop}[Local agreement]\label{prop:local_agreement}
Fix the model, the time index, and the perturbation directions $u^c$ in (\ref{eq:backward_perturbation}). On the states with positive filtered probability, the reference and POISE marginals share the first-order response
\begin{equation}\label{eq:joint_target_expansion}
\begin{gathered}
\alpha_{t|T,\star}^\xi(m)=\alpha_{t|t}^\xi(m)[1+\varepsilon V_t^\xi(m)]+\mathcal O(\varepsilon^2),\\
V_t^\xi(m)=\sum_c\theta^{\xi,c}[v_t^{\xi,c}(m)-\overline v_t^{\xi,c}],
\end{gathered}
\end{equation}
and agree through second order, with
\begin{equation}\label{eq:third_order_mismatch}
\begin{aligned}
\alpha_{t|T,\star}^\xi(m)-\alpha_{t|T}^\xi(m)&=-\varepsilon^3\alpha_{t|t}^\xi(m)E_t^\xi(m)+\mathcal O(\varepsilon^4),\\
E_t^\xi(m)&=\sum_{c<c'}K_t^{\xi,cc'}\left[\delta_t^{\xi,c}(m)+\delta_t^{\xi,c'}(m)\right].
\end{aligned}
\end{equation}
Consequently,
\begin{equation}\label{eq:first_order_target_agreement}
H^2(\alpha_{t|T,\star}^\xi,\alpha_{t|T}^\xi)=\frac{\varepsilon^6}{8}\sum_m\alpha_{t|t}^\xi(m)\left[E_t^\xi(m)\right]^2+\mathcal O(|\varepsilon|^7).
\end{equation}
\end{prop}

The proof is given in the Appendix. Dependence between destination factors first appears at second order through $K_t^{\xi,cc'}$, but that term does not depend on the retained state and is removed by normalization. The leading mismatch requires another source that feeds two destinations, at least one of which is also fed by $\xi$, and it scales with the product of three coupling weights. These are one-step local statements, not bounds uniform in $T$ or $C$.

\paragraph{Comparison with SED}
Writing each normalized update as $\alpha_{t|t}^\xi(m)[1+\varepsilon\Delta_t^\xi(m)]+\mathcal O(\varepsilon^2)$ and using (\ref{eq:destination_message_normalized}) gives
\begin{equation}\label{eq:baseline_first_order_comparison}
\begin{aligned}
\Delta_{t,\mathrm{POISE}}^\xi(m)&=V_t^\xi(m),\\
\Delta_{t,\mathrm{SED}}^\xi(m)&=\sum_c\overline d_t^{\xi,c}\theta^{\xi,c}[v_t^{\xi,c}(m)-\overline v_t^{\xi,c}],
\end{aligned}
\end{equation}
where $\overline d_t^{\xi,c}=\thickhat d_t^{\xi,c}/\sum_w\thickhat d_t^{\xi,w}$ when the SED update is defined and the denominator is nonzero; the SED coefficients depend only on forward quantities~\cite{karimi2020tractableinf} and are unaffected by the perturbation. SED reweights the destination terms and generally does not preserve their sum; this need not be scalar attenuation because terms can differ in sign. Whenever a first-order response differs from $V_t^\xi$, the same expansion with $k=1$ gives a Hellinger distance to the reference of order $|\varepsilon|$, compared with $|\varepsilon|^3$ for POISE.

\subsection{Relation to Belief Propagation}\label{sec:bp_relation}

In the two-slice dynamic Bayesian network of the LSIM, $q_t^\xi$ is a parent of $q_{t+1}^c$ for every $c\in\mathcal D_\xi$. Pearl's rule for the message from a node to one of its parents sums the product of the node's evidence message and its conditional distribution over the node and over the configurations of its remaining parents, weighted by their messages~\cite{pearl1988probabilistic}; with evidence message $\beta_{t+1}^c$ and parent messages $\alpha_{t|t}^w$, this has $\prod_{w\ne\xi}M(w)$ terms for a general transition model. Because the LSIM mixture (\ref{eq:joint_lsim_transition}) is additive in the parent states, as in additive belief-network models~\cite{dagum1993additive}, the sum collapses to the $C$ terms of (\ref{eq:destination_message}), and the resulting belief of $q_t^\xi$ is (\ref{eq:proposed_smoothed_marginal}) with $\beta_t^\xi$ from (\ref{beta_asvi_final}). With the factored-frontier forward step (\ref{alpha_zee_3})--(\ref{b_tilde_3}), POISE can therefore be read as the backward half of one loopy-belief-propagation sweep~\cite{murphy2001factored,murphy1999loopy} in closed form for LSIMs. The message identity is specific to the LSIM mixture, whereas the equivalence of the complete schedule is the result of~\cite{murphy2001factored}; iterating the sweep, which can improve accuracy~\cite{murphy2001factored,heskes2002expectation}, is not pursued.

\subsection{Computational Complexity}

The matrix--vector component responses dominate the cost:
\begin{equation}\label{eq:proposed_backward_complexity}
\mathcal O\left(T\sum_{\xi,c}M(\xi)M(c)\right)=\mathcal O(TC^2N^2),
\end{equation}
where $N=\max_cM(c)$. The filtered means, the products over destinations, and normalization add $\mathcal O(TC^2N)$ operations. Because (\ref{eq:destination_message_normalized}) uses only the response of its own pair, the factors can be accumulated pair by pair with $\mathcal O(CN)$ auxiliary backward workspace, and pairs with zero coupling weight can be skipped. SED's conditional-transition tensor has $\mathcal O(C^2N^2)$ entries; by (\ref{eq:destination_message}) its conditional messages could also be evaluated without the tensor, but its mixing coefficients require sums over squared conditional transitions~\cite{karimi2020tractableinf}, which remain an algorithm-specific cost. All three recursions have polynomial complexity, and their measured runtime differences arise from implementation and constant factors.

\section{Numerical Experiments}\label{sec:numerical_experiments}

The smoothing experiments use known parameters and exact Cartesian-state inference as the oracle~\cite{rabiner1989tutorial,zhong2001new}; all approximate recursions receive the same model and observations for each realization. Runtime and memory are measured on large synthetic models, and simulated classification is evaluated after fitting the class models.

\subsection{Random Models}\label{sec:data_simulation}

State counts are sampled from $\{2,\ldots,6\}$, and observation dimensions from $\{1,\ldots,5\}$. Initial probabilities and transition rows are normalized independent $\mathcal U(0,1)$ draws. Gaussian emission means have components from $\mathcal N(m,1)$ and diagonal variances from $\mathcal U(1,5)$. To cover outgoing strengths, a target channel $r$ is selected uniformly, $\theta^r\sim\mathcal U(0,C)$, and $\theta^{r,c}=\theta^r/C$. The remaining mass in each coupling column is distributed randomly among other sources, preserving column sums of one.

For each $C=2,\ldots,6$, we generate $10{,}000$ models and one sequence of length $T=20$ per model. For this experiment, channel state counts are redrawn until $\prod_c M(c)\leq729$, allowing exact joint inference. The factored reference (\ref{eq:joint_target_smoother}) is also run as a recursion on its own messages by direct summation, which is feasible at these sizes, and its distance to POISE is measured directly; this recursive discrepancy is not the one-step closure error with common inputs analyzed in Section~\ref{sec:method}. Every row of Table~\ref{tab:uniform_theta_errors_statistics}, including POISE--REF, uses the same models and sequences and is reported in two blocks: the randomized target channel $r$, whose outgoing strength $\theta^r\sim\mathcal U(0,C)$ is controlled, and all channels. Each model's distance is averaged equally over all $T=20$ time points, including $t=T$, and, in the all-channel block, over its $C$ channels; these values are then averaged equally over models. Pooled means give equal weight to each channel count. For Fig.~\ref{fig:est-plots}, $[0,C]$ is divided into $32$ equal-width bins of $\theta^r$, bins with fewer than $50$ models are omitted, no smoothing is applied, and the lower edge of each $\pm1$ SD band is clipped at zero.

\subsection{Long Sequences, Persistence, and Heterogeneous Coupling}\label{sec:long_protocol}

Robustness is examined with four binary channels, independent initial states with probability $0.5$, and Gaussian emissions with means $\pm1$ and unit standard deviation. Component transitions are $A^{w,c}=sI+(1-s)R^{w,c}$, where the rows of $R^{w,c}$ are Dirichlet$(1,1)$ draws and $s\in\{0,0.8,0.98\}$ sets the persistence. The coupling is $\Theta=0.7I+0.3W$, where the columns of $W$ are either Dirichlet$(1,1,1,1)$ draws (dense heterogeneous coupling) or place all their mass on channel~1 (shared hub). With $T\in\{20,100,500\}$ this gives $18$ conditions. Each coupling structure uses $30$ base models and $10$ sequences per model and persistence level; the shorter sequences are prefixes of the length-$500$ sequences.

Every estimate is compared with the same exact smoothed marginal, including a baseline without any backward update, which returns the factorized filtered marginal. For this long-sequence experiment, distances are averaged over channels and interior times $t<T$, then over sequences and models; the terminal time is excluded because every smoother returns the shared filtered marginal there. Besides the Hellinger distance, we report the accuracy of the most probable state against the simulated states. Intervals are obtained by a paired bootstrap that resamples base models, keeping the sequences of a model and their prefixes together, using $10{,}000$ resamples (seed $20261118$). Tail statistics are computed over individual channel--time points.

\subsection{Runtime and Memory}\label{sec:runtime_protocol}

The computational benchmark uses synthetic sequences from the generator of Section~\ref{sec:data_simulation}, with $N$ states in every channel, and the batched PyTorch implementations of SED and POISE. CPU execution uses one AMD EPYC 7402P thread in float64; GPU execution uses an NVIDIA A30 with $24$ GB memory in float32. The benchmark grid is $C,N\in\{2,4,8,16,32\}$. Backward-pass timings use $T=1000$, three warm-ups, and the median of $20$ repetitions, with GPU batch sizes $B=1$ and $1024$. Algorithm-specific conditional-transition and mixing-coefficient computations belong to SED's backward workload. Memory is reported both as peak allocation and as working memory excluding the returned backward and smoothed arrays.

The full E-step includes emissions, forward and backward recursions, and sufficient-statistic accumulation for $100{,}000$ sequences of length $100$. CPU times for the largest models are projected linearly from subsets of sequences, and cross-device comparisons include the stated precision difference.

\subsection{Simulated Classification Protocol}\label{sec:classification}
For each $C\in\{2,4,6\}$, we generate 1,000 pairs of LSIMs whose classes differ only in their transition matrices. At each sequence length $T\in\{10,20,50\}$, we fit one LSIM per class using 100 training sequences per class and 100 EM iterations, and evaluate classification accuracy on 100 test sequences per class. We compare SVI, SED, and POISE with exact EM. For SVI, a wrapper pools training statistics across sequences using the original MATLAB implementation for initialization (\texttt{mk\_influence}), the E-step (\texttt{enter\_evidence}), and the M-step (\texttt{maximize\_params}); this code fits full-covariance Gaussian emissions. SED and POISE are fitted and scored within the learning framework of~\cite{karimi2023tractablemle}, using its approximate forward likelihood (\ref{obs_decom}), and differ only in the backward recursion. Exact EM uses Cartesian-state inference for both fitting and test scoring. As a separate reference, we classify with the exact likelihoods of the two generating LSIMs.

\section{Results and Discussion}\label{sec:results}

\subsection{Accuracy on Random Models}

\begin{figure*}[t]
\centering
\subfloat[Two channels ($C=2$)\label{fig:theta_c2}]{\includegraphics[width=0.28\textwidth]{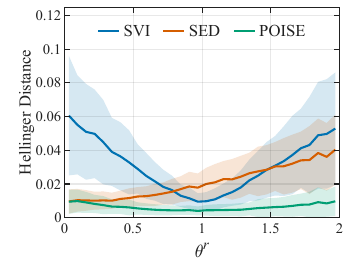}}\hfill
\subfloat[Four channels ($C=4$)\label{fig:theta_c4}]{\includegraphics[width=0.28\textwidth]{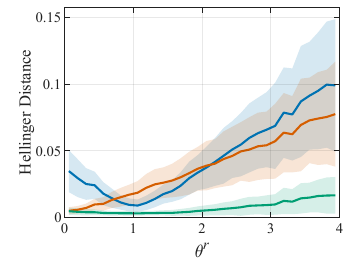}}\hfill
\subfloat[Six channels ($C=6$)\label{fig:theta_c6}]{\includegraphics[width=0.28\textwidth]{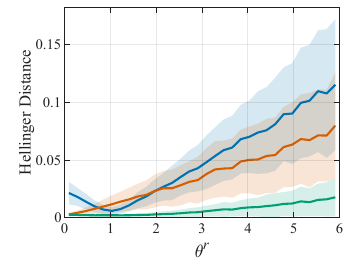}}
\caption{Dependence of smoothing error on outgoing influence: Hellinger distance to exact smoothed marginals of the target channel versus its total outgoing strength $\theta^r$ ($10{,}000$ models per channel count). Lines show means and shaded bands $\pm1$ SD within each $\theta^r$ bin.}
\label{fig:est-plots}
\end{figure*}

Table~\ref{tab:uniform_theta_errors_statistics} shows lower mean Hellinger distance for POISE than for SED and SVI at every tested channel count under both averages. Averaged over all channels and equally over $C=2,\ldots,6$, the distance is $0.0069$ for POISE, $0.0185$ for SED, and $0.0312$ for SVI, reductions of $62.6\%$ and $77.8\%$ computed from the unrounded pooled means; POISE is lower than SED in $49{,}999$ of $50{,}000$ models and lower than SVI in all of them. On the target channel, the pooled mean Hellinger distances were $0.0334$ for SED, $0.0427$ for SVI, and $0.0069$ for POISE. Relative to SED and SVI, POISE reduced the target-channel error by $79.3\%$ and $83.8\%$, respectively. Fig.~\ref{fig:est-plots} shows how the target-channel error depends on $\theta^r$. The POISE error stays low across the full range and rises only slightly at the largest strengths. The SED error is close to that of POISE near $\theta^r=0$ and grows steadily with $\theta^r$. The SVI error is elevated at small strengths, is smallest near $\theta^r=1$, and grows fastest at large strengths. This pattern is consistent with Section~\ref{sec:method}: the first-order departure of SED from the factored reference scales with the coupling weights that it reweights, whereas the leading POISE mismatch scales with the product of three coupling weights.

Under both averages, POISE and REF differ in mean distance to the exact smoother by at most $10^{-4}$, and their direct distance, with each recursion run on its own messages, is $1.4$--$2.6\times10^{-4}$. Section~\ref{sec:long_results} shows that this discrepancy is not small in every regime.

\begin{table}
\centering
\caption{Random models, $T=20$: mean Hellinger distance to the exact smoothed marginals over all time points, for the randomized target channel $r$ and averaged over all channels. REF is the exact marginal of the factored surrogate (\ref{eq:joint_target_smoother}), run on its own messages; POISE--REF is their direct distance ($\times10^{-4}$).}

\setlength{\tabcolsep}{4pt}
\begin{tabular}{lccccc}
\hline
Method / $C$ & 2 & 3 & 4 & 5 & 6 \\
\hline
\multicolumn{6}{l}{\emph{Target channel $r$}} \\
SVI & 0.0309 & 0.0379 & 0.0451 & 0.0491 & 0.0506 \\
SED & 0.0213 & 0.0310 & 0.0386 & 0.0394 & 0.0368 \\
POISE & \textbf{0.0063} & \textbf{0.0068} & \textbf{0.0074} & \textbf{0.0072} & \textbf{0.0068} \\
REF & 0.0063 & 0.0068 & 0.0074 & 0.0072 & 0.0068 \\
\hdashline
POISE--REF & 1.79 & 1.87 & 1.86 & 1.62 & 1.38 \\
\hline
\multicolumn{6}{l}{\emph{All channels}} \\
SVI & 0.0308 & 0.0323 & 0.0330 & 0.0312 & 0.0285 \\
SED & 0.0209 & 0.0206 & 0.0197 & 0.0170 & 0.0142 \\
POISE & \textbf{0.0063} & \textbf{0.0068} & \textbf{0.0074} & \textbf{0.0073} & \textbf{0.0069} \\
REF & 0.0062 & 0.0067 & 0.0073 & 0.0072 & 0.0069 \\
\hdashline
POISE--REF & 1.79 & 2.57 & 2.58 & 2.25 & 1.86 \\
\hline
\end{tabular}
\label{tab:uniform_theta_errors_statistics}
\end{table}

\subsection{Long-Sequence Robustness}\label{sec:long_results}

Table~\ref{tab:long_sequence} reports dense coupling at $T=500$. POISE has the lowest mean Hellinger distance at every persistence level, $56\%$, $45\%$, and $23\%$ below SED for $s=0$, $0.8$, and $0.98$, with paired $95\%$ intervals excluding zero in all three conditions. Across all 18 conditions, the reduction relative to SED is $23$--$59\%$.

\begin{table}
\centering
\caption{Long sequences: mean Hellinger distance to the exact smoothed marginals for dense heterogeneous coupling, four binary channels, and $T=500$, by component persistence $s$. The last row is the direct distance between POISE and REF.}
\setlength{\tabcolsep}{5pt}
\begin{tabular}{lccc}
\hline
Method & $s=0$ & $s=0.8$ & $s=0.98$ \\
\hline
No backward update & 0.0329 & 0.0860 & 0.0556 \\
SVI & 0.0073 & 0.0308 & 0.0470 \\
SED & 0.0032 & 0.0184 & 0.0167 \\
POISE & \textbf{0.0014} & \textbf{0.0102} & \textbf{0.0129} \\
REF & 0.0014 & 0.0104 & 0.0108 \\
\hdashline
POISE--REF & 0.0001 & 0.0031 & 0.0051 \\
\hline
\end{tabular}
\label{tab:long_sequence}
\end{table}

The advantage narrows as persistence increases. At $s=0.98$, REF is closer to the exact smoother than POISE ($0.0108$ against $0.0129$), and the state accuracy of POISE is $0.17$ percentage points lower than that of SED (paired $95\%$ interval $[-0.274,-0.083]$). In this condition POISE also makes rare extended overconfident errors: its 99.9th-percentile pointwise Hellinger error is $0.733$, against $0.281$ for SED, and its longest run above the post hoc threshold $H>0.25$ lasts 44 steps, against 6.

\subsection{Computational Efficiency for Large Models}\label{sec:efficiency}

At $C=32$, the measured SED/POISE backward-time ratios are $2.4$--$3.6$ on CPU, $2.3$--$2.8$ on GPU with $B=1$, and $2.3$--$3.3$ on GPU with $B=1024$ across the tested state counts. For $C=N=32$, POISE processes the full $100{,}000$-sequence E-step in $579$~s on GPU, compared with $1526$~s for SED, a speedup of $2.64$ that also includes the shared emissions, forward pass, and sufficient-statistic accumulation; the corresponding single-core projections are approximately $8$ and $25$ hours. The ratio of SED to POISE working memory is $0.93$--$2.84$ when returned arrays are excluded, and that of peak memory $0.98$--$1.64$, so POISE uses less memory in most but not all configurations. Between-session timing drift is approximately $10\%$, and the backward benchmark at $B=1024$, $C=N=32$ is excluded because it exceeds GPU memory.

\subsection{Classification After Learning}

\begin{table*}[t]
\centering
\caption{Simulated classification accuracy (mean $\pm$ SD across 1,000 LSIM pairs at each channel count; 200 test sequences per pair). The last row uses the known generating parameters and exact likelihoods.}
\label{tab:cls_acc}
\resizebox{\textwidth}{!}{%
\begin{tabular}{l|ccc|ccc|ccc}
\hline
 & \multicolumn{3}{c|}{$C=2$} & \multicolumn{3}{c|}{$C=4$} & \multicolumn{3}{c}{$C=6$} \\
Method & $T=10$ & $T=20$ & $T=50$ & $T=10$ & $T=20$ & $T=50$ & $T=10$ & $T=20$ & $T=50$ \\
\hline
SVI & $0.632\pm0.083$ & $0.727\pm0.103$ & $0.858\pm0.105$ & $0.633\pm0.085$ & $0.738\pm0.104$ & $0.881\pm0.091$ & $0.669\pm0.103$ & $0.778\pm0.115$ & $0.906\pm0.086$ \\
SED & $0.661\pm0.088$ & $0.757\pm0.102$ & $0.881\pm0.095$ & $0.665\pm0.089$ & $0.772\pm0.101$ & $0.906\pm0.079$ & $0.698\pm0.105$ & $0.806\pm0.109$ & $0.926\pm0.072$ \\
POISE & $0.660\pm0.088$ & $0.757\pm0.103$ & $0.881\pm0.095$ & $0.664\pm0.089$ & $0.771\pm0.101$ & $0.906\pm0.079$ & $0.698\pm0.105$ & $0.805\pm0.109$ & $0.925\pm0.073$ \\
\hline
Exact EM & $0.661\pm0.088$ & $0.758\pm0.103$ & $0.882\pm0.095$ & $0.666\pm0.091$ & $0.773\pm0.102$ & $0.907\pm0.078$ & $0.700\pm0.107$ & $0.807\pm0.109$ & $0.927\pm0.071$ \\
\hline
Generating LSIM & $0.738\pm0.079$ & $0.816\pm0.088$ & $0.910\pm0.081$ & $0.778\pm0.077$ & $0.860\pm0.074$ & $0.946\pm0.052$ & $0.802\pm0.085$ & $0.881\pm0.077$ & $0.957\pm0.046$ \\
\hline
\end{tabular}}
\end{table*}

Across all nine simulated settings, the reported mean classification accuracy of POISE was $0.1$--$0.2$ percentage points below that of exact EM (Table~\ref{tab:cls_acc}). POISE and SED had the same rounded mean in four settings; SED was $0.1$ percentage points higher in the other five. Paired differences (POISE minus SED) ranged from $-0.11$ to $+0.01$ percentage points, with $95\%$ intervals excluding zero in four settings. Both methods exceeded SVI in every setting, although that comparison also reflects differences in emission model and initialization. The gap between exact EM and classification with the known generating parameters was larger in every setting ($2.8$--$11.2$ percentage points).

\subsection{Discussion and Future Directions}

The average accuracy advantage of POISE is not uniform. When a source other than the retained channel feeds multiple destinations, their messages can be dependent, and POISE's product approximation omits that dependence. Under persistent dense coupling, its distance to the factored reference grew, and we observed rare runs of overconfident estimates and slightly lower state accuracy than with SED. There the factored reference is more accurate than POISE, so a better closure of the same reference, through iterated belief propagation, expectation propagation, or structured beliefs that retain selected pairwise dependencies~\cite{murphy2001factored,heskes2002expectation}, is a direct target. SED has less extreme observed errors in this persistent dense setting; the experiments do not establish a general safety ordering.

The simulated classification experiment compares complete pipelines: relative to exact EM, POISE differs both in the E-step used for fitting and in the approximate forward likelihood used for test scoring. Its small observed gap to exact EM does not establish accuracy of all EM sufficient statistics or guarantee likelihood ascent. Exact smoothing comparisons were feasible for at most six channels; the larger models were used to assess computational cost.

\section{Conclusion}\label{sec:conclusion}

POISE specializes factored-frontier smoothing to LSIMs through a closed-form product of destination messages at $\mathcal O(TC^2N^2)$ cost. Its normalized update agrees locally with the factored reference through second order, compared with the generally first-order departure of SED. Experiments show lower mean Hellinger error and faster execution than SED, but persistent dense coupling produces rare extended overconfident errors and slightly worse state decoding. In simulated classification, POISE and exact EM yielded mean accuracies within $0.2$ percentage points across all tested channel counts and sequence lengths. These results motivate closures that retain selected dependencies while preserving tractable computation.

\section*{Appendix: Proof of Proposition~\ref{prop:local_agreement}}\label{apx:local_agreement}

Fix the model, $\xi$, $t$, and the perturbation directions; write $\alpha=\alpha_{t|t}^\xi$, restrict to its positive support, and drop the indices $\xi$ and $t$ from $\delta^c$, $K^{cc'}$, $V$, $E$, $G$, and $G^\star$. Applying (\ref{eq:mean_response_identity}) to the neutral and perturbed messages gives $\sum_w\theta^{w,c}\overline v_t^{w,c}=0$. With independent draws $q_t^w\sim\alpha_{t|t}^w$ for $w\ne\xi$, define the zero-mean variables
\begin{equation}\label{eq:apx_centered_other_sources}
\widetilde Y^c=\sum_{w\ne\xi}\theta^{w,c}\left[v_t^{w,c}(q_t^w)-\overline v_t^{w,c}\right],
\end{equation}
whose covariances are $\expec[\widetilde Y^c\widetilde Y^{c'}]=K^{cc'}$ for $c\ne c'$. Each destination factor in (\ref{eq:joint_backward_propagation}) then equals $f_c(m)+\varepsilon\widetilde Y^c$ with $f_c(m)=1+\varepsilon\delta^c(m)$, and $G(m)=\prod_cf_c(m)$ by (\ref{eq:destination_message_normalized}). Expanding the product in (\ref{eq:reference_expectation}) and taking expectations, the terms linear in the $\widetilde Y^c$ vanish and
\begin{equation}\label{eq:apx_reference_expansion}
G^\star(m)=G(m)+\varepsilon^2\sum_{c<c'}K^{cc'}\prod_{c''\ne c,c'}f_{c''}(m)+\varepsilon^3\kappa_3+\mathcal O(\varepsilon^4),
\end{equation}
where $\kappa_3=\sum_{c<c'<c''}\expec[\widetilde Y^c\widetilde Y^{c'}\widetilde Y^{c''}]$ does not depend on $m$. Since $\sum_c\delta^c=V$, we have $\prod_{c''\ne c,c'}f_{c''}(m)=1+\varepsilon[V(m)-\delta^c(m)-\delta^{c'}(m)]+\mathcal O(\varepsilon^2)$ and $G(m)=1+\varepsilon V(m)+\mathcal O(\varepsilon^2)$. With $K=\sum_{c<c'}K^{cc'}$, (\ref{eq:apx_reference_expansion}) becomes
\begin{equation}\label{eq:apx_reference_factored}
G^\star(m)=\left(1+\varepsilon^2K+\varepsilon^3\kappa_3\right)G(m)-\varepsilon^3E(m)+\mathcal O(\varepsilon^4).
\end{equation}
The first factor is state independent and cancels in (\ref{eq:joint_target_smoother}). Because $\sum_m\alpha(m)\delta^c(m)=0$, also $\sum_m\alpha(m)E(m)=0$, so the normalizer of $\alpha G^\star$ equals $(1+\varepsilon^2K+\varepsilon^3\kappa_3)\sum_j\alpha(j)G(j)+\mathcal O(\varepsilon^4)$ with $\sum_j\alpha(j)G(j)=1+\mathcal O(\varepsilon^2)$. Dividing gives (\ref{eq:third_order_mismatch}). The first-order response (\ref{eq:joint_target_expansion}) follows from $G(m)=1+\varepsilon V(m)+\mathcal O(\varepsilon^2)$ and $\sum_m\alpha(m)V(m)=0$, and (\ref{eq:first_order_target_agreement}) follows from the local expansion of the squared Hellinger distance: two distributions on the support that both tend to $\alpha$ and differ by $\varepsilon^k\alpha(m)D(m)+\mathcal O(|\varepsilon|^{k+1})$ satisfy $H^2=\tfrac18\varepsilon^{2k}\sum_m\alpha(m)D(m)^2+\mathcal O(|\varepsilon|^{2k+1})$, here with $k=3$ and $D=-E$. This follows by writing $\sqrt{P}-\sqrt{Q}=(P-Q)/(\sqrt{P}+\sqrt{Q})$ and using $P,Q=\alpha+\mathcal O(\varepsilon)$ on the fixed positive support.

\bibliographystyle{IEEEtran}
\bibliography{POISE_references}

\end{document}